\documentclass[11pt,letterpaper]{article}
\usepackage[margin=1in]{geometry}
\usepackage{amsmath,amssymb,amsthm,microtype}
\usepackage{xcolor,tikz}
\usepackage[colorlinks=true,allcolors=blue!50!black]{hyperref}

\newtheorem{theorem}{Theorem}
\newtheorem{lemma}[theorem]{Lemma}
\newcommand{\E}{\mathbb E}
\newcommand{\R}[1]{[\lfloor #1\rfloor,\lceil #1\rceil]}

\title{A Note on Lossless Online Rounding\\for Unit-Job Reservations}
\author{Changdao He\\[6pt]\small Department of Computing Science, University of Alberta\\[3pt]\small\texttt{mhe14@ualberta.ca}}
\date{}
\begin{document}
\maketitle
\begin{abstract}
% In this note, we study lossless online rounding for unit-job reservations on $k$ identical machines. At each integer time, a batch of jobs arrives together with a feasible fractional allocation over eligible execution slots. The scheduler must immediately reserve a slot for each accepted job and cannot revise earlier decisions. We ask when a randomized scheduler can assign every job to each eligible slot with probability exactly equal to its prescribed fraction.

% We prove that such lossless online rounding is possible whenever every job can wait at most two slots. Allowing a wait of three slots makes lossless rounding impossible for every fixed $k$, even with only two batches. The positive result extends to capacitated bipartite matching when at most two resources span each batch boundary. Rounding the two resource loads and their sum to adjacent integers uniquely determines the joint distribution of their reservation counts. This allows us to condition each new assignment on the reservations already made.
In this note, we study lossless online rounding for unit-job reservations
on $k$ identical machines. At each integer time, a batch of jobs arrives
together with a feasible fractional allocation over eligible execution
slots. The scheduler must immediately and irrevocably reserve an
execution slot for each accepted job. We ask whether a randomized
online algorithm can preserve every prescribed job--slot marginal
while maintaining feasibility.

We establish a sharp threshold in terms of job slack. For jobs with
slack at most two, every feasible fractional allocation admits lossless
online rounding. For jobs with slack at most three, no online rounding
algorithm can achieve a rounding factor greater than
$(6k+2)/(6k+3)$, even with only two arrival batches. Our positive result extends to capacitated bipartite matching with
known resource availability intervals, provided that at most two
resources span each batch boundary. The construction combines integral
flow decomposition with a coupling argument that preserves the joint
distribution of outstanding reservation counts.

\end{abstract}
\newpage
\section{Introduction}
Job scheduling concerns when and on which machines to process a collection of jobs. Each machine can process at most one job at a time. A job's processing time specifies how long it needs a machine, while its release time and deadline specify when it can run. In online scheduling, the scheduler learns about each job only when it is released and must make decisions without knowing future arrivals.

\paragraph{Unit jobs.}
We consider $k$ identical machines and divide time into slots of equal length. A \emph{unit job} requires one machine for exactly one slot. Thus, scheduling a unit job amounts to choosing a single eligible slot with an available machine. A job $j$ with integer release time $r_j$ and integer completion deadline $d_j>r_j$ has eligible start slots
\[
 T_j=\{r_j,r_j+1,\ldots,d_j-1\}.
\]
Slot $t$ represents the interval $[t,t+1)$. The \emph{slack} $s_j=d_j-r_j-1$ is the longest time the job can wait before starting.

\paragraph{Reservations and commitment.}
We use the term \emph{unit-job reservation} for the following commitment rule. At each time $r$, the scheduler observes the entire batch $B_r$ of jobs released at $r$. Before slot $r$ begins, it must either reject each job or specify the exact slot in which it will run. Each slot accommodates at most $k$ jobs. Once made, a reservation cannot be moved or revoked.

For example, on one machine a job released at time 1 with deadline 4 may run in slot 1, 2, or 3. If the scheduler reserves slot 2, it must reject a new job released at time 2 with deadline 3, even if slot 3 is still free. The first job's flexibility ends when the scheduler makes the reservation.

\paragraph{Online rounding.}
A fractional policy may distribute a job's allocation over several eligible slots. When batch $B_r$ arrives, the policy supplies a nonnegative fraction $q_{jt}$ for each new job $j$ and eligible slot $t$. These fractions remain fixed and satisfy
\[
 \sum_{t\in T_j}q_{jt}\le1\quad\text{for each job }j,\qquad
 \sum_{j:t\in T_j}q_{jt}\le k\quad\text{for each slot }t.
\]
An \emph{online rounding algorithm} converts these fractions into feasible, irrevocable reservations without seeing future batches. Can it assign each job $j$ to each slot $t$ with probability $q_{jt}$?

Suppose two jobs compete for the same single available slot. Serving either job gives throughput one. If the policy gives each job half the slot, a fair coin implements both targets. Independent coin flips would sometimes reserve the slot twice. With several batches, the scheduler must coordinate its decisions even before it knows which jobs will compete for the remaining capacity.

\newpage
\paragraph{The rounding guarantee.}
We fix the finite job sequence and its fractional allocations independently of the rounding randomness. A rounding algorithm has factor $\beta$ if, for every feasible input and eligible pair,
\[
 \Pr[j\text{ is assigned to slot }t]\ge\beta q_{jt}.
\]
We call the rounding \emph{lossless} when each probability equals $q_{jt}$ exactly. These are unconditional probabilities over the algorithm's random choices. Since the possible assignments of a job are mutually exclusive, lossless rounding gives
\[
 \Pr[j\text{ is accepted}]=\sum_{t\in T_j}q_{jt},\qquad
 \mathbb E\!\left[\sum_{j\text{ accepted}}w_j\right]
 =\sum_j w_j\sum_{t\in T_j}q_{jt}.
\]
Thus an $\alpha$-competitive fractional policy for weighted throughput retains its guarantee after lossless rounding. The rounding question also makes sense for a policy that leaves capacity unused or favors particular start times.

\paragraph{Where does losslessness break down?}
A larger slack gives a job more choices, but it also allows past decisions to constrain more future slots. After processing batch $r$, a scheduler facing slack at most one can have reservations only in slot $r+1$ among the future slots. With slack two, both $r+1$ and $r+2$ may already be occupied. A later job eligible for both slots depends on their joint availability. We show that the scheduler can coordinate these two counts exactly.
\begin{theorem}\label{th:main}
For every integer $k\ge1$, lossless online rounding is possible for slack at most two. For slack at most three, every online rounding algorithm has factor at most $(6k+2)/(6k+3)$, even on two batches.
\end{theorem}
For one machine the upper bound is $8/9$. We do not claim tightness. Naor et al.~\cite[Section 6]{nsw} give an upper bound of $2\sqrt{2}-2$ for general bipartite matching. Their final job can request a pair drawn from arbitrarily many previously requested resources. With slack three, at most three slots span a batch boundary, so their construction does not transfer directly.

\paragraph{Proof idea.}
We keep the number of reservations in each outstanding slot within the floor and ceiling of its fractional load. We impose the same requirement on their sum. For two slots these bounds and the prescribed means determine the joint distribution uniquely. This lets us round each new batch conditional on the actual reservations already made. With three slots, a future job can require any pair of them to have a free place between them. Section 6 shows why no distribution can always meet these demands.

\paragraph{Machine labels.}
If each job requests fraction $q_{jt}/k$ on each machine in slot $t$, fix an independent uniform permutation of machines for each slot. Give the $\ell$th job reserved there the $\ell$th machine in that order. The slot algorithm ignores the permutations, so each machine--slot marginal is exactly $q_{jt}/k$. This argument requires symmetry for the machine-level guarantee.

\newpage
\paragraph{Related work.}
Throughput scheduling aims to maximize the number or total weight of jobs completed by their deadlines. Eberle, Megow, and Schewior~\cite{ems} study commitment to completing admitted jobs. Our model also fixes the execution slot at release. Our objective is to preserve a supplied allocation, including its choice of slots.

Buchbinder, Naor, and Wajc~\cite{bnw} study which fractional matchings permit lossless online rounding. Taking machine--slot pairs as offline vertices and splitting each $q_{jt}$ equally among the $k$ machines gives a general factor of $0.652$ by Naor, Srinivasan, and Wajc~\cite[Theorem 3.9]{nsw}. Our upper bound adapts their three-vertex example~\cite[Section 6]{nsw}. Pollner, Saberi, and Wikum~\cite{psw} study approximate rounding with two stages and unrestricted overlap. Here we allow arbitrarily many batches and restrict the resources shared across successive stages. In the related fixed-duration rental model of Nekouyan et al.~\cite{rental}, service starts on arrival. Here the choice of start time is itself part of the rounding decision.

\section{Rounding across a batch boundary}
Consider a finite set of resources $i$ with integer capacities $c_i$. Jobs arrive in batches $1,\ldots,H$. Each resource has a known interval $[a_i,b_i]$ of batch indices in which jobs may request it. Within that interval, eligibility is arbitrary. A job may use at most one resource. Write $q_{ji}$ for its fractional assignment, zero on ineligible pairs, with job sums at most one and resource sums at most $c_i$. Define
\[
 S_h=\{i:a_i\le h<b_i\}.
\]
Only resources in $S_h$ can carry commitments from the first $h$ batches into a later decision. Here $b_i$ is the last \emph{possible} request batch, even if no job requests $i$ then.
\begin{theorem}\label{th:general}
Given the intervals $[a_i,b_i]$ in advance, if $|S_h|\le2$ at every boundary, there is a lossless online rounding algorithm. For rational fractions it uses polynomially many arithmetic operations on numbers of polynomial bit length per batch and can sample in expected polynomial time.
\end{theorem}
For reservations of slack at most two, slot $t$ has $b_t=t$ and can be requested only at $t-2,t-1,t$. Hence $S_h\subseteq\{h+1,h+2\}$. This proves the positive part of Theorem~\ref{th:main} once Theorem~\ref{th:general} is established. One can simply introduce slot $h+2$ at step $h$, without knowing the horizon.

\paragraph{The invariant.}
Write $I(x)=\R{x}$. For a set $S$ of at most two resources with fractional loads $y_i$, call a random integer vector $Z$ \emph{balanced} if
\[
 \E Z_i=y_i,\qquad Z_i\in I(y_i),\qquad
 \sum_{i\in S} Z_i\in I\Bigl(\sum_{i\in S}y_i\Bigr)
 \quad\text{(bounds hold almost surely).}
\]
\begin{lemma}\label{lem:law}
For fixed loads on at most two resources, all balanced vectors have the same distribution.
\end{lemma}
\begin{proof}
Each $X_i=Z_i-\lfloor y_i\rfloor$ is a bit of mean $p_i=y_i-\lfloor y_i\rfloor$. For two bits, the sum bound forbids $(1,1)$ if $p_1+p_2\le1$ and forbids $(0,0)$ if $p_1+p_2\ge1$. Thus $\Pr[X_1=X_2=1]=\max\{0,p_1+p_2-1\}$. The two means determine the remaining entries. For zero or one bit the claim is immediate.
\end{proof}

For example, if both loads are $1/2$, rounding each separately could leave both resources occupied with probability $1/2$ and both free otherwise. A later job requesting half of each could then be served at most half the time. Balancing the sum forces exactly one occupied resource, leaving the other available with the required probability.

\newpage
\section{An integral decomposition for one batch}
Fix batch $h$. Let $C=\{i:a_i\le h\le b_i\}$ be the active resources, $A=S_{h-1}$ the incoming set and $B=S_h$ the outgoing set. Both $A$ and $B$ lie in $C$. Write
\[
 y_i=\sum_{g<h}\sum_{j\in B_g}q_{ji},\qquad
 v_i=y_i+\sum_{j\in B_h}q_{ji}\qquad(i\in C).
\]
We have $y_i=0$ on $C\setminus A$. Write $y(A)=\sum_{i\in A}y_i$ and $v(B)=\sum_{i\in B}v_i$.
\begin{lemma}\label{lem:batch}
Using only fractional data through batch $h$, one can construct a distribution on integer counts $D$ on $A$ and partial assignments $M$ of the new jobs such that
\begin{enumerate}
\setlength{\itemsep}{0pt}
\item $D$ is balanced for the incoming loads, and $\Pr[(j,i)\in M]=q_{ji}$.
\item Extending $D$ by zero on $C\setminus A$, the totals $U_i=D_i+|\{j:(j,i)\in M\}|$ satisfy $U_i\le c_i$ in every outcome. The restriction of $U$ to $B$ is balanced for the updated loads.
\end{enumerate}
\end{lemma}
\begin{proof}
Route old counts through node $u$ and new assignments through job nodes. Merge these flows at the resources. Node $w$ collects the totals that survive the batch.
\begin{center}
\begin{tikzpicture}[x=1.75cm,y=.78cm,>=stealth,every node/.style={font=\small},vertex/.style={draw,circle,minimum size=6mm,inner sep=1pt}]
\node[vertex] (s) at (0,0) {$s$};
\node[vertex] (u) at (1,1) {$u$};
\node[vertex] (j) at (1,-1) {$j$};
\node[vertex] (a) at (2.6,1.15) {$r$};
\node[vertex] (b) at (2.6,0) {$r{+}1$};
\node[vertex] (c) at (2.6,-1.15) {$r{+}2$};
\node[vertex] (w) at (4.1,-.65) {$w$};
\node[vertex] (t) at (5.2,.4) {$t$};
\foreach \x/\y in {s/u,u/a,u/b,a/t,b/w,c/w,w/t} \draw[->] (\x)--(\y);
\foreach \x/\y in {s/j,j/a,j/b,j/c} \draw[->,blue!60!black,dashed] (\x)--(\y);
\end{tikzpicture}

\small Figure 1. Batch $r$ with slack two. Dashed arcs show one new job. The return arc is omitted.
\end{center}
\begin{center}
\renewcommand{\arraystretch}{1.17}
\begin{tabular}{lll}
\hline
Arc & Flow & Bounds\\ \hline
$s\to u$ & $y(A)$ & $I(y(A))$\\
$u\to i$, $i\in A$ & $y_i$ & $I(y_i)$\\
$s\to j$, $j\in B_h$ & $\sum_i q_{ji}$ & $[0,1]$\\
$j\to i$, $q_{ji}>0$ & $q_{ji}$ & $[0,1]$\\
$i\to w$, $i\in B$ & $v_i$ & $I(v_i)$\\
$i\to t$, active $i\notin B$ & $v_i$ & $[0,c_i]$\\
$w\to t$ & $v(B)$ & $I(v(B))$\\ \hline
\end{tabular}
\end{center}
Close the circulation with an arc $t\to s$ carrying the total outflow of $s$, bounded between zero and $\sum_i c_i$. Conservation holds even for $i\in A\cap B$, where old and new flows merge. Since $c_i$ is integral, $\lceil v_i\rceil\le c_i$.

Each integral circulation gives $D_i$ on $u\to i$ and selects the unit job--resource arcs as $M$. The source arc of each job permits at most one selection. Conservation gives totals $U_i$ on the resource exits. The arcs incident to $u$ and $w$ enforce both sets of count bounds. Decomposing the displayed flow into integral circulations preserves all arc means, proving the lemma. Section~\ref{sec:implementation} gives the decomposition explicitly.
\end{proof}

\newpage
\section{Coupling the decomposition to the schedule}
The counts $D$ in Lemma~\ref{lem:batch} represent hypothetical earlier reservations. Sampling the lemma's distribution directly could yield a count smaller than the number of places already taken. The following procedure reconciles the counts before making any new commitment.

\paragraph{Online algorithm.}
Process the batches in chronological order, including empty ones. At each batch $h$ perform the following steps.
\begin{enumerate}
\item Compute a distribution $\mathcal D_h$ from Lemma~\ref{lem:batch}. Fix all decomposition choices using the fractional prefix alone, independently of the realized reservations.
\item Read the vector $Z$ of actual earlier reservation counts on $A$. Given $Z=z$, use fresh randomness to draw $(D,M)$ from $\mathcal D_h$ conditional on $D=z$.
\item Commit precisely the assignments in $M$, rejecting all other jobs of $B_h$. Retain the updated counts on $B$ for the next step. Earlier assignments stay fixed.
\end{enumerate}
\begin{proof}[Proof of Theorem~\ref{th:general}, correctness]
We prove by induction that before each batch, the vector $Z$ is balanced for $y$ on $A$ and all earlier assignments are feasible with their prescribed marginals. Initially the incoming set is empty.

\paragraph{The conditional draw exists.}
Fix the input. By induction $Z$ is balanced, and by Lemma~\ref{lem:batch} so is the hypothetical vector $D$ under $\mathcal D_h$. Since $|A|\le2$, Lemma~\ref{lem:law} implies
\begin{equation}\label{eq:match}
 \Pr[Z=z]=\Pr_{\mathcal D_h}[D=z]\qquad\text{for every }z.
\end{equation}
In particular every state reached with positive probability has positive mass in the decomposition. This includes deterministic counts when the corresponding loads are integers.

\paragraph{The unconditional distribution is preserved.}
Let $(\widehat D,\widehat M)$ denote the actual draw. For any event $E$ concerning the pair of counts and assignments, the law of total probability gives
\begin{align*}
 \Pr[(\widehat D,\widehat M)\in E]
 &=\sum_z \Pr[Z=z]\Pr_{\mathcal D_h}[(D,M)\in E\mid D=z]\\
 &=\sum_z \Pr_{\mathcal D_h}[(D,M)\in E,\ D=z]
 =\Pr_{\mathcal D_h}[E],
\end{align*}
where the sums omit zero-mass states and the second line uses~\eqref{eq:match}. Taking $E=\{(j,i)\in M\}$ gives exactly $q_{ji}$. These marginals need not hold conditional on a particular history.

\paragraph{Capacity and induction.}
Because $\widehat D=Z$, the totals in Lemma~\ref{lem:batch} equal the actual counts after the update. Hence every active resource respects capacity. Inactive resources receive no new jobs. The unconditional law just proved makes the updated counts on $B$ balanced for $v$. Since $B$ is the next incoming set, this completes the induction.
\end{proof}

\newpage
\section{Exact sampling and running time}\label{sec:implementation}
\paragraph{A two-slot example.}
On one machine, batch 1 contains two jobs, one with fraction $0.3$ on slot 2 and the other with fraction $0.5$ on slot 3. Both have deadline 4. All unspecified fractions are zero. The incoming counts at batch 2 must have probabilities $0.2,0.3,0.5$ on $(0,0),(1,0),(0,1)$, respectively. Indeed, the sum bound excludes $(1,1)$.

Batch 2 contains one job with deadline 5 and fractions $(0.5,0.3,0.2)$ on slots $(2,3,4)$. The following is one valid decomposition. The outgoing counts include old reservations in slot 3.
\begin{center}
\begin{tabular}{cccc}
\hline
Incoming $(D_2,D_3)$ & Mass & New reservation & Outgoing $(U_3,U_4)$\\ \hline
$(0,0)$ & $0.2$ & slot 4 & $(0,1)$\\
$(1,0)$ & $0.3$ & slot 3 & $(1,0)$\\
$(0,1)$ & $0.5$ & slot 2 & $(1,0)$\\ \hline
\end{tabular}
\end{center}
The realized incoming counts select a single row here. The new job always runs, and the outgoing loads $(0.8,0.2)$ have exactly one occupied slot in every outcome. In general several rows can share an incoming state, so the algorithm must sample among them.

\begin{proof}[Proof of Theorem~\ref{th:general}, implementation]
Let $x$ be the fractional circulation of Section 3 with arc set $E$. Tighten every arc interval, including the return arc, to $[\ell_e,b_e]=I(x_e)$. These fixed bounds are integral and have width at most one.

\paragraph{Integrality.}
In any feasible circulation with a nonintegral arc, conservation precludes a node incident to just one nonintegral arc. Hence the undirected multigraph of such arcs contains a cycle. Perturb flow around it, adding on forward arcs and subtracting on backward arcs. Both signs of a sufficiently small perturbation preserve the bounds. Thus every vertex of this bounded polytope is integral, which gives the decomposition in Lemma~\ref{lem:batch} even for real data.

\paragraph{Computing the support.}
For rational $x$, take a common denominator $L$ and set $f=Lx$. Find an integral circulation $g$ in the fixed bounds, fixing arcs tight at $f/L$ to their tight values. This is feasible by integrality with those arcs fixed. Choose the largest $m\le L$ satisfying
\[
 (L-m)\ell_e\le f_e-mg_e\le (L-m)b_e\qquad(e\in E).
\]
Tight arcs impose no restriction. On other arcs each nonzero coefficient of $m$ after rearrangement is $\pm1$ and each slack is a positive integer. Thus $m$ is a positive integer. Record $g$ with multiplicity $m$ and replace $(f,L)$ by $(f-mg,L-m)$. Either $L=0$ or a new arc becomes tight and all old tight arcs remain fixed. Hence at most $|E|+1$ terms suffice.

The multiplicities sum to the original denominator and their weighted average reproduces $x$. All integers have polynomial bit length in the prefix encoding, since the product of input denominators suffices. Each circulation computation takes polynomial time. Keep terms matching $Z$ and sample proportionally to their multiplicities by drawing a uniform integer below their sum. Rejection from the next power of two takes fewer than two trials in expectation.
\end{proof}

\newpage
\section{Three outstanding slots}
The obstruction already appears with three unit-capacity slots of load $1/2$ each. A future job might request half of any two. For exact rounding, each such pair would have to contain a free slot almost surely. This would force at most one occupied slot, contradicting the expected count of $3/2$. We quantify this argument for arbitrary capacity, adapting the three-vertex example of Naor et al.~\cite[Section 6]{nsw}.

\begin{proof}[Proof of the upper bound in Theorem~\ref{th:main}]
Fix an algorithm with factor $\beta$. At time 1, for each $t\in\{2,3,4\}$ release $k-1$ jobs with fraction one on $t$ and one job with fraction $1/2$ on $t$. All jobs have deadline 5 and all other fractions are zero. Thus each job has slack three, and each of the three slots has fractional load $k-1/2$.

Let $N_t$ be the number of reservations in slot $t$ after this batch. Summing the marginal lower bounds for the jobs targeting $t$ gives $\E N_t\ge\beta(k-1/2)$. This remains valid if the algorithm sometimes uses eligible slots of zero fractional mass. Since $N_t\le k-1+\mathbf 1_{\{N_t=k\}}$, the number $F$ of full slots among the three satisfies
\[
 \E F=\sum_{t=2}^4\Pr[N_t=k]\ge 3\bigl(\beta(k-1/2)-(k-1)\bigr).
\]
Exactly $\binom F2$ pairs are simultaneously full. Using $\binom F2\ge F-1$ and averaging over the three pairs gives a pair $\{a,b\}$ with
\[
 \Pr[N_a=N_b=k]\ge \tfrac13(\E F-1)
 \ge \beta(k-1/2)-(k-1)-\tfrac13 .
\]
Choose the pair from the distribution induced by the common first batch, before any random choices are realized. This defines a fixed input for the algorithm.

At time 2 reveal one job of deadline 5 requesting half of each of $a,b$. Both loads reach exactly $k$. The job's two target events are disjoint, and both are impossible when the pair is full. Consequently
\[
 \beta\le\Pr[\text{new job receives }a\text{ or }b]
 \le 1-\Pr[N_a=N_b=k]\le k+\tfrac13-\beta(k-\tfrac12).
\]
Rearranging gives $\beta\le(k+1/3)/(k+1/2)=(6k+2)/(6k+3)$.
\end{proof}
The slack threshold is sharp for losslessness. The optimal factor at slack three remains open.

\paragraph{Use of AI.}
ChatGPT 6.3 Astra assisted with drafting and with developing the two-resource coupling and the quantitative extension of the three-vertex example.

\end{document}